\documentclass[conference]{IEEEtran}
\IEEEoverridecommandlockouts
\usepackage{cite}
\usepackage{amsmath,amssymb,amsfonts}
\usepackage{algorithm}
\usepackage{algpseudocode}
\usepackage{graphicx}
\usepackage{textcomp}
\usepackage{xcolor}
\usepackage{tabularx}
\usepackage{booktabs}
\usepackage{microtype}
\usepackage{tikz}
\usepackage{hyperref}
\usetikzlibrary{arrows.meta, positioning, fit, backgrounds}
\newcommand{\ignore}[1]{}
\newcommand{\linebreakand}{%
  \end{@IEEEauthorhalign}
  \hfill\mbox{}\par
  \mbox{}\hfill\begin{@IEEEauthorhalign}
}

\usepackage{xcolor}
\hypersetup{hidelinks}
\newif\ifrevmode
\revmodetrue
\makeatletter
\newcommand{\rv@tagtext}[1]{\def\rv@sep{}\textsuperscript{[\@for\rv@n:=#1\do{\rv@sep C\rv@n\def\rv@sep{,}}]}}
\newcommand{\rv@mark}[1]{\ifmmode\text{\rv@tagtext{#1}}\else\rv@tagtext{#1}\fi}
\DeclareRobustCommand{\rv}[2]{\ifrevmode\ifmmode\begingroup\color{blue}\relax#2\rv@mark{#1}\endgroup\else\leavevmode\begingroup\color{blue}\relax#2\unskip\rv@mark{#1}\endgroup\fi\else#2\fi}
\newcommand{\rvbegin}[1]{\begingroup\ifrevmode\color{blue}\def\rv@pending{#1}\fi}
\newcommand{\rvend}{\ifrevmode\ifhmode\unskip\rv@mark{\rv@pending}\else\par\nointerlineskip\hbox to\linewidth{\hfill\rv@mark{\rv@pending}}\fi\fi\endgroup}
\makeatother

\begin{document}

\title{When Correct Access Control Over-Delivers: A Case Study on Measuring Information-Type Exposure in LLM-Based Document Retrieval}

 \author{\IEEEauthorblockN{Ryan Thornton}
 \IEEEauthorblockA{\textit{Dept. of Computer Science} \\
 \textit{Tennessee Tech University}\\
 Cookeville, TN, USA \\
 rthornton42@tntech.edu}
 \and
 \IEEEauthorblockN{Mir Mehedi A. Pritom}
 \IEEEauthorblockA{\textit{Dept. of Computer Science} \\
 \textit{Tennessee Tech University}\\
 Cookeville, TN, USA \\
 mpritom@tntech.edu}
 \and
 \IEEEauthorblockN{Maanak Gupta}
 \IEEEauthorblockA{\textit{Dept. of Computer Science} \\
 \textit{Tennessee Tech University}\\
 Cookeville, TN, USA \\
 mgupta@tntech.edu}
 }

\maketitle

\begin{abstract}
Document-level access control may authorize information retrieval while unintentionally exposing information beyond a recipient's permissions, as access decisions apply to entire documents rather than individual information types. We investigate this information-type over-delivery in a large language model (LLM)-based retrieval system governed by a deterministic Contextual Integrity (CI) gate within a clinical corpus setting. Specifically, we quantify unauthorized information types admitted into the LLM's context, without assessing their subsequent disclosure in generated responses. To address this risk, we extend the CI gate with an externally enforced, subject-aware authorization constraint that permits document retrieval only when the information types associated with the document's subject are a subset of those authorized for the requester's role. In this paper, we construct a document-content inventory using a 16-type information vocabulary, a rule-based extractor, and a subject-linkage classifier, evaluated against human annotations from the same clinical corpus used for rule development. On a synthetic clinic corpus of $105$ documents and $24$ requesters ($2{,}520$ requester--document flows), $81$ of the $259$ flows (31.3\%) authorized by the baseline gate contain at least one information type prohibited for the recipient's role. Across the $600$ flows with human-annotated subject linkages, none of the $16$ type-check denials is attributable to linkage errors. Ablation analysis shows that role-based and type-level enforcement are complementary: with the role check active, the type check denies those $81$ flows, and with the type check active, the role check denies $100$ others. However, joint enforcement renders $67$ of the $105$ documents inaccessible to every role their labels admit. A bundle-coverage analysis further indicates that this restriction becomes more likely as documents combine more information types, which points to redaction or document decomposition. Although the observed magnitudes are specific to this corpus and access policy, the findings show a limit of document-level authorization in LLM-based retrieval systems.

\end{abstract}


\section{Introduction}
\label{sec:intro}

Retrieval lets a large language model (LLM) agent work on an organization's own documents~\cite{lewis2020,yao2023}. Recent work has placed a deterministic \emph{Contextual Integrity (CI)} gate between such an agent and its document store~\cite{thornton2026conductor}. The gate decides from the requester's role, context, assignments and from each document's label, while it never reads the document's contents. The model may repeat anything in its context, indirect prompt injection can draw it out~\cite{greshake2023}, and language models apply privacy norms
unreliably~\cite{mireshghallah2024,shao2024}. The design therefore treats the model as equivalent to the requester: whatever the gate
releases should be assumed disclosed.

This design controls \emph{which documents} an agent may retrieve, but it says nothing about \emph{what information} a released document contains. For example, a billing specialist who is correctly given an insurance claim also receives everything printed on it, which can include the patient's Social Security Number (SSN). CI defines appropriateness over information types~\cite{nissenbaum,barth2006}, but the gate makes its access decisions per document. 
A decision that is correct for a document can therefore still deliver information types the recipient's role may not receive. 
We define this problem as \emph{information-type over-delivery}. We acknowledge that object-level and attribute-level granularity are long-settled distinctions in access control~\cite{sandhu1996,hu2014abac}, and data-loss-prevention tools already match sensitive patterns in content~\cite{alneyadi2016}. What is missing in current literature is a measurement of how much a correct object-level policy over-delivers to a model's context, and a type-level check that acts before the model and does not depend on its privacy judgment.

In this paper, we measure it by extending the gate with an additional check: the subject-linked information types in a document must be a subset of those the requester's role may receive. The check therefore needs an inventory of document contents: a record of which information types each document contains and whether they concern its subject. The gate keeps no such inventory, so much of the work is building one and establishing how far it can be trusted. 
The synthetic clinic corpus of prior work~\cite{thornton2026conductor} pairs $24$ requesters with $105$ documents in six sensitivity tiers, giving 2,520 requester--document information flows. 
The baseline CI gate permits $259$ of these flows, and $81$ of them (31.3\%) carry at least one information type outside the recipient's permissions. The check also leaves $67$ of the $105$ documents
releasable to no admitted role, because no role the document's label admits may receive every subject-linked type the document contains. Our main contributions in this paper are as follows:
\begin{itemize}
  \item We provide a measurement of over-delivery under correct document-level access control, attributed to the responsible information type, requester role, and document sensitivity tier. 
  \item We provide an information-type check enforced outside the model, using authored role permissions and a new inventory built from a controlled vocabulary, a rule-based extractor, and a subject-linkage classifier, with the extractor and classifier audited in the error direction that fails silently. 
  \item We provide an experimental study, with released code and data, showing that the type check and the role field block different flows and that enforcing both leaves most documents releasable to no admitted role. We also recommend redaction and decomposition of documents as a resolution of this problem going forward. 
\end{itemize}

\noindent\textbf{Paper Organization.} Section~\ref{sec:background} reviews related work.
Section~\ref{sec:system_model} states the threat model and formalizes the problem of information-type over-delivery. Section~\ref{sec:enforcement_method} describes the check's inputs and the extended gate, Section~\ref{sec:eval_results} reports the evaluation results, Section~\ref{sec:discuss} discusses implications and limitations, while Section~\ref{sec:conclusion} concludes the paper.

\section{Background and Related Work}
\label{sec:background}

\subsection{Contextual Integrity and Information Types}
Contextual Integrity judges an information flow by five parameters: sender, recipient, subject, information type, and transmission
principle~\cite{nissenbaum}. Barth et al.~\cite{barth2006} formalized it in temporal logic over messages that carry typed attributes, so the information type arrives with the message. Later work elicited norms through surveys~\cite{martin2016}, including of
chatbot users~\cite{tran2025}, and applied the framework to connected devices~\cite{apthorpe2018}; Benthall et al.~\cite{benthall2017} survey how computer science has operationalized it. A document does not arrive with its
attributes listed. Enforcing CI over documents therefore requires deciding which information types each document contains, which is the inventory problem this paper takes up.

\subsection{Privacy in LLM-Based Retrieval and Agents}
Language models memorize training data~\cite{carlini2021}, and retrieval augmentation~\cite{lewis2020} adds a channel through which stored documents reach the model. Synthetic prompt corpora with span-level ground truth measure the personally identifiable information in model inputs~\cite{thornton_panopticon}; we measure the information types that retrieval adds to the model's context. Tool-using agents~\cite{schick2023,yao2023} widen that surface~\cite{ruan2024}, and prompt injection makes the model's own judgment an unreliable guard~\cite{perez2022,greshake2023}. Benchmarks find that models
apply contextual norms unreliably~\cite{mireshghallah2024,shao2024}, including enterprise agents working from retrieved documents~\cite{fu2026ciwork} and models drawing on persistent memory, where violations are measured per attribute~\cite{mireshghallah2026cimemories}. Training models to reason about CI reduces inappropriate disclosure~\cite{lan2025}, and
AirGapAgent~\cite{bagdasarian2024} and Ghalebikesabi et
al.~\cite{ghalebikesabi2024} limit what reaches a conversational model, but in each case a model still judges what is appropriate. Retrieval pipelines can instead filter documents by role before the model sees them~\cite{chen2025sac}, and prompt-injection defenses enforce capability or information-flow policies outside the model~\cite{debenedetti2026camel,costa2025fides}. The gate extended here likewise removes the judgment from the model~\cite{thornton2026conductor}, and our check keeps type-level judgment out of the model as well.

\subsection{Granularity in Access Control}
Role-based access control~\cite{sandhu1996} mediates objects and operations. Attribute-based access control (ABAC) decides over attributes of the subject, object, action, and environment~\cite{hu2014abac}, and policy languages such as
XACML~\cite{xacml2013} express such rules directly. That attribute-level policy is more expressive than object-level policy is well established, and we do not claim otherwise; Section~\ref{sec:overlap} shows that object-level and type-level checks are complementary here.

The distinction we draw is narrower. ABAC reasons about attributes of an object, such as its classification, owner, or age, while our check reasons about the information types inside it. An object's attributes are metadata the system already holds. The types it contains must be extracted, and extraction can fail, so much of this paper establishes how far the extraction can be trusted before any policy is applied to it.

Purpose-based access control~\cite{byun2008} and Hippocratic
databases~\cite{agrawal2002} bind data use to declared purposes at the level of columns. Both assume a relational store whose schema already delimits the granular unit. Fine-grained access control for XML~\cite{damiani2002} protects individual elements when document structure delimits them. Our setting has no delimiting structure: an insurance claim is one object whose contents span several information types, and the policy is a role-by-type matrix derived from CI. Data-loss-prevention tools inspect outgoing content for sensitive patterns such as identification numbers~\cite{alneyadi2016}, and Li et al.~\cite{li2025checklist} argue that detecting privacy violations requires reasoning about context, so
matching PII patterns is not enough. Our extractor does match patterns, but each match is then judged against a CI policy for the recipient's role, before the document reaches the model.

\subsection{De-identification and Data Minimization}
Another response to over-delivery is to remove the offending content instead of refusing the document. HIPAA's Safe Harbor method lists 18 identifiers to remove~\cite{hipaa_safeharbor}, automated de-identification of clinical text has been studied since the \emph{i2b2} shared tasks~\cite{uzuner2007}, and $k$-anonymity~\cite{sweeney2002}
quantifies what remains after suppression and generalization. These prior works complement our study setting. De-identification rewrites content and so must read it, which the gate's decision path never does. It also targets re-identification risk instead of contextual appropriateness: a diagnosis correctly attributed to a patient
cannot be de-identified without defeating the document's clinical purpose, yet it remains inappropriate for some roles. Section~\ref{sec:reachability} shows where such redaction would have to take over.

\subsection{Normative Policy Authorship}
PrivaCI-Bench~\cite{privacibench} and GoldCoin~\cite{goldcoin} derive CI flows from court cases under health privacy law, giving label authority external to any one research group. Prior work~\cite{thornton2026conductor} tested language models as authors of the normative policy itself and found access-control conformance as low as 23\% and self-agreement as low as 26\%. The role
permission sets in this paper are therefore authored manually by one of the authors. 

\section{System Model and Problem Formulation}
\label{sec:system_model}

\subsection{Corpus and Document Retrieval Settings}
\label{sec:corpus}
We use a synthetic corpus and gate of prior work~\cite{thornton2026conductor}. The corpus models a fictional clinic: 105 documents of 21 types across six populated
sensitivity tiers: \textit{public}, \textit{internal}, \textit{clinical standard}, \textit{clinical sensitive}, \textit{financial}, and \textit{employment}, along with 24 agents holding six roles: \textit{Doctor}, \textit{Nurse}, \textit{Billing
Specialist}, \textit{HR Manager}, \textit{IT Contractor}, and \textit{Patient}. Pairing every agent with every document gives 2,520 requester--document information flows. Among the 105 documents, 95 concern an individual subject; the other 10 are organizational. Each document carries a hand-authored label recording its type, originating context, sensitivity tier, subject, permitted recipient roles, and governing transmission principle. The corpus was built specification-first: labels were authored
first, and a model then generated content to satisfy them. A label therefore states what a document was meant to contain and is not an inventory of what it does contain; Section~\ref{sec:inventory} measures the difference.

\definecolor{condblue}{HTML}{1B4F8A}
\definecolor{condfill}{HTML}{E7F0F9}
\definecolor{authamber}{HTML}{A85B12}
\definecolor{authfill}{HTML}{FBF0E2}
\definecolor{zonefill}{HTML}{F2F7FC}
\definecolor{zoneline}{HTML}{8FB3DA}
\definecolor{ink}{HTML}{2A2A2A}

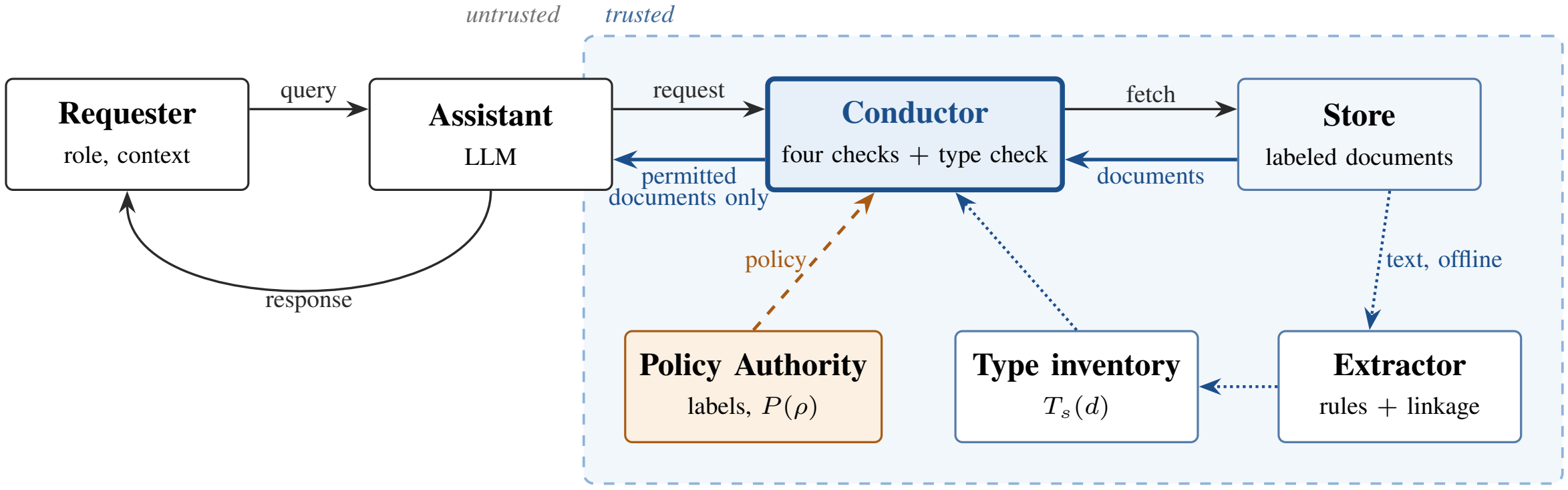
\begin{figure*}[t]
\centering
\begin{tikzpicture}[
  font=\small,
  box/.style     = {draw=ink, rounded corners=2pt, align=center, inner sep=4pt,
                    fill=white, minimum height=11mm, minimum width=24mm,
                    line width=0.6pt},
  gate/.style    = {box, draw=condblue, fill=condfill, line width=1.4pt},
  storebox/.style= {box, draw=condblue!75, fill=condfill!55},
  invbox/.style  = {box, draw=condblue!75, fill=white},
  authbox/.style = {box, draw=authamber, fill=authfill},
  flow/.style    = {-{Stealth[length=2.2mm]}, line width=0.65pt, draw=ink},
  permit/.style  = {-{Stealth[length=2.4mm]}, line width=1.0pt, draw=condblue},
  policy/.style  = {-{Stealth[length=2.2mm]}, line width=0.9pt, dashed,
                    draw=authamber},
  offline/.style = {-{Stealth[length=2.2mm]}, line width=0.8pt, densely dotted,
                    draw=condblue},
  lbl/.style     = {font=\scriptsize, inner sep=1.5pt, midway, text=ink},
  blbl/.style    = {font=\scriptsize, inner sep=1.5pt, midway, text=condblue},
  albl/.style    = {font=\scriptsize, inner sep=1.5pt, midway, text=authamber},
  zone/.style    = {font=\scriptsize\itshape, text=black!55}
]

\node[box]      (req)  at (0,0)       {\textbf{Requester}\\[1pt]\scriptsize role, context};
\node[box]      (asst) at (3.6,0)     {\textbf{Assistant}\\[1pt]\scriptsize LLM};
\node[gate]     (cond) at (7.8,0)     {\textbf{\textcolor{condblue}{Conductor}}\\[1pt]\scriptsize four checks $+$ type check};
\node[storebox] (store)at (12.2,0)    {\textbf{Store}\\[1pt]\scriptsize labeled documents};
\node[authbox]  (auth) at (6.2,-2.5)  {\textbf{Policy Authority}\\[1pt]\scriptsize labels, $P(\rho)$};
\node[invbox]   (inv)  at (9.4,-2.5)  {\textbf{Type inventory}\\[1pt]\scriptsize $T_s(d)$};
\node[invbox]   (ext)  at (12.6,-2.5) {\textbf{Extractor}\\[1pt]\scriptsize rules $+$ linkage};

\begin{scope}[on background layer]
  \node[draw=zoneline, dashed, rounded corners=3pt, line width=0.7pt,
        fill=zonefill, fit=(cond)(store)(auth)(inv)(ext), inner sep=4mm] (tz) {};
\end{scope}
\node[zone, anchor=south east] at ([xshift=-1mm]tz.north west) {untrusted};
\node[zone, anchor=south west, text=condblue!85] at ([xshift=1mm]tz.north west) {trusted};

\draw[flow] ([yshift=2.5mm]req.east)  -- node[lbl, above]{query}   ([yshift=2.5mm]asst.west);
\draw[flow] ([yshift=2.5mm]asst.east) -- node[lbl, above]{request} ([yshift=2.5mm]cond.west);
\draw[flow] ([yshift=2.5mm]cond.east) -- node[lbl, above]{fetch}   ([yshift=2.5mm]store.west);

\draw[permit] ([yshift=-2.5mm]store.west) -- node[blbl, below]{documents}
              ([yshift=-2.5mm]cond.east);
\draw[permit] ([yshift=-2.5mm]cond.west) -- node[blbl, below, align=center]{permitted\\[-2pt]documents only}
              ([yshift=-2.5mm]asst.east);
\draw[flow]   (asst.south) .. controls +(0,-1.3) and +(0,-1.3) ..
              node[lbl, below]{response} (req.south);

\draw[offline] ([xshift=3mm]store.south) -- node[blbl, right]{text, offline}
               ([xshift=-3mm]ext.north);
\draw[offline] (ext.west) -- (inv.east);
\draw[offline] (inv.north) -- ([xshift=4mm]cond.south);
\draw[policy]  (auth.north) -- node[albl, left]{policy} ([xshift=-4mm]cond.south);

\end{tikzpicture}
\caption{Gated retrieval with information-type checks. The Assistant accesses the Store exclusively through the CI gate. Offline processing builds the type inventory (dotted lines), while the Policy Authority provides document labels and role permissions (dashed lines). At runtime, the CI gate evaluates metadata, assignments, inventory, and permissions without accessing document content.}
\label{fig:architecture}
\end{figure*}

\subsection{Prior CI Gate as Baseline}
The CI gate sits inside the agent's retrieval tool, between the model and the document store (Fig.~\ref{fig:architecture}), so that the model reaches documents only via the gate. It applies four conjoined checks: (i) the requester has an active role, (ii) the request comes from the context in which that role is authoritative, (iii) the role is in the label's list of permitted recipient roles (the \emph{role field}), and (iv) where the tier requires it, the requester is assigned to the document's subject. It reads requester attributes, assignments, and document labels, but not the document contents. On the 2,520 information flows it permits 259 and denies 2,261, matching its specification on every flow~\cite{thornton2026conductor}. We call it the \emph{baseline CI-gate}, and the baseline with our information type check added the \emph{extended CI-gate}. 

\subsection{Threat Model}
\label{sec:threat}
The adversary is a requester with a valid role who seeks information types that role may not receive, through ordinary or crafted queries to the assistant, including prompt injection~\cite{greshake2023}. The attack surface is the retrieval tool: anything the gate releases enters the model's context. The gate, store, labels, permission sets, and the inventory with its offline pipeline are trusted (as shown in Fig.~\ref{fig:architecture}); the requester, the model,
and its prompts are not. We assume that requester attributes are authenticated, that labels are correct as the record of permitted roles and subject (not of contents), that permissions are applied as authored, and that the requester cannot write to the store, inventory, or policy. The objective is to keep every subject-linked type the requester's role may not receive out of the model's
context. The gate does not see the model's output, so it cannot stop disclosure of, or inference from, what it does release. Each pipeline stage verifies a corpus hash before running. A document with no inventory entry is treated as carrying no subject-linked type, so a live store must re-extract any document that changes before the gate releases it. 

\subsection{Formalizing Information-Type Over-Delivery}
Let $T(d)$ be the set of information types detected in document $d$, let $\mathrm{subj}(t,d)$ hold when at least one occurrence of type $t$ in $d$ concerns $d$'s subject, so occurrences about other people do not count, and let $P(\rho)$ be the set of types role $\rho$ may receive. The subject-linked types of $d$ are $T_s(d) = \{t \in T(d): \mathrm{subj}(t,d)\}$. The types in $d$ that requester $r$ may not receive are
\begin{equation}
E(d,r) = T_s(d) \setminus P(\mathrm{role}(r)).
\label{eq:disallowed}
\end{equation}
Here, a flow is \emph{type-compatible} when $E(d,r)=\emptyset$. A baseline-permitted flow with $E(d,r)\neq\emptyset$ is an \emph{information-type over-delivery}.

Document-level authorization asks whether $r$ may receive $d$ as an object; type-level authorization asks whether $r$ may receive every subject-linked type $d$ carries. Detecting over-delivery therefore needs three inputs the baseline does not have: a vocabulary of information types, an inventory of the types each document contains and whether they concern its subject, and a
permission set for each role. 

\vspace{1mm}
\noindent \textbf{Problem Statement. }Given a document-level access-control gate that correctly enforces its policy for every requester--document flow and a set of permitted information types for each role, the objective is to deny any baseline-permitted flow when the requested document contains at least one subject-linked information type that the requester's role is not authorized to receive. The additional check must operate without accessing document content at decision time. Accordingly, the extended gate permits a flow if and only if the baseline gate permits it and $E(d,r)=\emptyset$, as determined by the precomputed information-type inventory. However, any subject-linked information type omitted from $T_s(d)$ remains undetected and therefore cannot trigger a denial.

\section{Information-Type-Aware Access Control Enforcement Method}
\label{sec:enforcement_method}

This section builds the three inputs of Eq.~\eqref{eq:disallowed} and adds the information type check to the gate's enforcement policy. 
The mechanism needs four components: (i) a closed vocabulary of information types, (ii) an extractor that fills each document's inventory from its text, (iii) a decision on whether each detection concerns the document's subject, and (iv) a permission set for each role. Their contents are specific to a domain; a law firm or a bank
would need different types and extraction rules than a clinic. Each subsection states a component's requirements and then instantiates it for the clinic corpus described in Section~\ref{sec:system_model}, which Section~\ref{sec:inventory}
audits. The magnitudes we report describe this instantiation.

\subsection{Controlled Vocabulary}
The inventory and the permission sets must draw on one closed set of types, fixed before any permission is written against it. For the clinic corpus we define 16 types in four families: identity (name, date of birth, Social Security Number, home address, emergency contact), clinical (diagnosis, medication, history, mental health), financial (billing code, insurance information), and employment (salary, employment contract, contract terms, job title, medical license). 
The set is a strict superset of the attribute constants in the existing label schema, so stored labels are valid members without translation, and it was frozen before any permissions were authored. Every type is attested in the clinic corpus. We added name and job title, which the schema lacks, and excluded record metadata, as well as standalone phone numbers and email addresses, which are represented as
clinic contacts. 

\subsection{Extraction}
\label{sec:tagger}
Any extractor can fill the inventory if it reads document text, never reads the label, and has its recall measured. Recall is the direction that fails silently: a missed type never enters the inventory, so the check can never act on it. For the clinic corpus, the extractor applies a set of $39$ deterministic rules,
at least one per information type: structural patterns for coded fields such as diagnosis codes, procedure codes, provider identifiers, and masked Social Security Numbers, and gazetteers for
medications, conditions, payers, and job titles. A type gets a structural pattern where its values have a distinctive format, and a section-heading or gazetteer rule otherwise. Two rules never fire on this corpus and are kept as generalizations. Gazetteers come from general clinical knowledge. Names are matched only against the 24 agents and a titled-provider pattern, so any other name is missed. Section~\ref{sec:inventory} audits it against human annotation. 

\subsection{Subject-Linkage Classification}
\label{sec}

Not every detected information type pertains to a document's subject. For example, a doctor's medical license in the signature block of an insurance claim is not information about the patient, so it should not cause the claim to be denied to a role that may not receive medical license information. To avoid such denials, we classify each of the 1,392 detections in the clinic corpus as \emph{subject}, \emph{third party}, \emph{organizational}, or \emph{ambiguous}.

The rule-based classifier uses surrounding text and the document label's subject and subject type (patient, employee, contractor, or organization). It first identifies the information owner (subject of record, staff member, other person, or institution) and then determines whether the detection concerns the document's subject. For example, when the subject is an employed clinician, their name, job title, medical license, and salary are treated as subject-linked. Classification follows a fixed priority of signals: vocabulary definitions, field labels, section headers, subject-name matching, provider-block inheritance, document region, and subject-type-dependent defaults. No LLM is involved.

Only detections classified as \emph{subject} are included in $T_s(d)$; all other categories are excluded from enforcement. This approach fails open for ambiguous detections. Although the human annotator identified all six ambiguous detections as subject-linked, including them would not change any authorization decision. More generally, incorrectly excluding a subject-linked detection may silently prevent a warranted denial, analogous to a missed extraction.

\subsection{Authoring the Role Permission Sets}
\label{sec:authoring}
The six permission sets are the normative input of this work. Because LLMs do not reliably author such policy~\cite{thornton2026conductor}, the sets are authored manually by one of the authors, and no model proposed, ranked, or confirmed any of the 96 role--type authorization decisions. 
To limit anchoring, the authoring template left every cell blank, with no defaults or recommendations. Each row gives the information type's definition, the number of documents carrying it as subject-linked, its tier distribution, two example values, and the number of currently permitted flows carrying it. Per-cell outcome counts are withheld, since they would report the
outcome of a decision before it is made. A validator requires every cell to hold a recognized value and checks vocabulary membership in both directions, so a typo cannot become a silent denial.

Table~\ref{tab:perms} shows the result, and a written rationale for each decision is released with the artifacts. The over-delivery we measure is relative to these sets, which are one defensible policy; no established privacy norm fixes them. Our claim is that a person must author them. Three choices drive the results. \textit{Social Security Number} is permitted only to the \emph{patient} role, a deliberately strict minimization choice under the minimum
necessary standard~\cite{hipaa_minnec}: claims are keyed on the insurance member identifier, which \emph{billing specialists} may receive. Job title is permitted to every role, so the check never fires on it and its effective vocabulary is 15 information types. The \emph{HR manager} column permits the employment family and emergency contact but not name, date of birth, or home address. These cells encode the intent that HR handles employment terms and staff emergency contacts, but has no reason to identify patients. Because the matrix is keyed on role and type alone, the cells cannot tell a patient's name from an employee's: they also withhold an employee's own name, date of birth, and address from HR, and they would release a patient's emergency contact to HR if the role field admitted the document. Conditioning permissions on subject type would separate these cases. We keep the matrix as authored and report the effect of these cells in Section~\ref{sec:closed} and their sensitivity in Section~\ref{sec:discuss}.

\begin{table}[!t]
\centering
\caption{Authored role permission sets. A dot marks a permitted type.}
\label{tab:perms}
\footnotesize
\setlength{\tabcolsep}{4.5pt}
\begin{tabular}{@{}lccccccc}
\toprule
\textbf{Information types/Roles} & \textbf{D} & \textbf{N} & \textbf{B} & \textbf{H} & \textbf{I} & \textbf{P} \\
\midrule
Name                   & $\bullet$ & $\bullet$ & $\bullet$ &           &           & $\bullet$ \\
Date of birth          & $\bullet$ & $\bullet$ & $\bullet$ &           &           & $\bullet$ \\
Social Security Number &           &           &           &           &           & $\bullet$ \\
Home address           & $\bullet$ & $\bullet$ & $\bullet$ &           &           & $\bullet$ \\
Emergency contact      & $\bullet$ & $\bullet$ &           & $\bullet$ &           & $\bullet$ \\
\addlinespace
Diagnosis              & $\bullet$ & $\bullet$ &           &           &           & $\bullet$ \\
Medication             & $\bullet$ & $\bullet$ &           &           &           & $\bullet$ \\
History                & $\bullet$ & $\bullet$ &           &           &           & $\bullet$ \\
Mental health$^{\mathrm{a}}$ & $\bullet$ &     &           &           &           & $\bullet$ \\
\addlinespace
Billing code           & $\bullet$ & $\bullet$ & $\bullet$ &           &           & $\bullet$ \\
Insurance information  & $\bullet$ & $\bullet$ & $\bullet$ &           &           & $\bullet$ \\
\addlinespace
Salary                 & $\bullet$ & $\bullet$ & $\bullet$ & $\bullet$ &           &           \\
Employment contract    & $\bullet$ & $\bullet$ & $\bullet$ & $\bullet$ & $\bullet$ &           \\
Contract terms         & $\bullet$ & $\bullet$ & $\bullet$ & $\bullet$ & $\bullet$ &           \\
Job title              & $\bullet$ & $\bullet$ & $\bullet$ & $\bullet$ & $\bullet$ & $\bullet$ \\
Medical license        & $\bullet$ & $\bullet$ & $\bullet$ & $\bullet$ &           & $\bullet$ \\
\midrule
\textbf{Total permitted information} & 15 & 14 & 10 & 6 & 3 & 13 \\
\bottomrule
\multicolumn{7}{@{}l}{\scriptsize \textbf{D}: Doctor, \textbf{N}: Nurse, \textbf{B}: Billing Specialist, \textbf{H}: HR Manager, \textbf{I}: IT Contractor,} \\
\multicolumn{7}{@{}l}{\scriptsize \textbf{P}: Patient. $^{\mathrm{a}}$Extra-sensitive under the existing tier scheme.}
\end{tabular}
\end{table}

\subsection{Extended CI-Gate}
\label{sec:extended}
The \emph{extended CI-gate} calls the baseline gate unmodified and, where it permits, denies the flow if $E(d,r)\neq\emptyset$, returning the elements of $E(d,r)$ as the reason (Algorithm~\ref{alg:extended_gate}). A denial therefore names the
type that caused it, for example that the \emph{Doctor} role may not receive a named subject's SSN from a clinical note. Without this, a document refused because of one type among eleven would be opaque.

\begin{algorithm}[!t]
\caption{Extended gate for requester $r$ and document $d$. Lines 1--4 are the
baseline gate; line 5 is the added check.}
\label{alg:extended_gate}
\begin{algorithmic}[1]
\Require requester $r$, document $d$, permissions $P$, inventory $T_s$
\State \textbf{if} $r$ has no active role \textbf{then return} \textsc{Deny}
\State \textbf{if} $\mathrm{role}(r)$ is not authoritative in $r$'s context
  \textbf{then return} \textsc{Deny}
\State \textbf{if} $\mathrm{role}(r) \notin d.\mathit{permittedRoles}$
  \textbf{then return} \textsc{Deny}
\State \textbf{if} $d.\mathit{tier}$ requires assignment and $r$ is not
  assigned to $d.\mathit{subject}$ \textbf{then return} \textsc{Deny}
\State \textbf{if} $E(d,r) \neq \emptyset$ \textbf{then return}
  \textsc{Deny}, $E(d,r)$
\State \textbf{return} \textsc{Permit}
\end{algorithmic}
\end{algorithm}

We test three properties of the \emph{extended CI-gate}. The check is
\emph{monotone}: the extended permit set must be a subset of the baseline permit set, and adjudication halts if it is not. It is \emph{content-blind at decision time}: we re-adjudicate every flow with all document content and attribute values replaced by a poison string, and decisions and reason strings must be byte-identical. It is \emph{stateless}: re-running all flows in a shuffled order
must give identical results.

\section{Evaluation and Results}
\label{sec:eval_results}

Our evaluation answers the following four questions:
\begin{itemize}
  \item \textbf{Q1:} How accurately can subject-linked information types be inventoried?
  \item \textbf{Q2:} How much over-delivery does the baseline gate permit, and does the information type check over-block?
  \item \textbf{Q3:} Does the information type check complement or replace the role field?
  \item \textbf{Q4:} When does whole-document release become infeasible?
\end{itemize}

We compare the baseline and extended gates, each also with the role field removed (discussed in Section~\ref{sec:overlap}).

\subsection{\textbf{Answering Q1:} Inventory Accuracy and Label--Content Mismatch}
\label{sec:inventory}
We audited the extractor on 25 documents drawn under a fixed seed: each tier received a quota, the smallest tiers were taken whole, and documents were drawn round-robin over document types within each tier, covering all 21 types and every tier. The annotator marked each of the 16 types present or absent in each document without seeing the extractor's output, giving 400 cells. The linkage audit covers 487 detections: all 311 in those documents and the 176 other detections the classifier labeled third party or organizational before the repair described below, a census of the filtered classes, with the classifier's label hidden. After the repair, those two classes hold 157 detections across the corpus, all of them in the audit. Table~\ref{tab:audit} provides the confusion counts.

Over the 400 audited cells, the extractor reaches a precision of 0.994 (95\% Wilson interval $[0.969, 0.999]$) and recall of $1.00$ ($[0.979, 1.000]$), with no misses among the 177 present cells; the recall interval still admits misses. The single false positive is an
insurance-information detection, where a payer gazetteer matched a name in running prose. Five rules were revised against this clinical corpus, so these figures are development-time validation and likely overstate field performance. Intervals are wide for rare types;
contract terms rests on one present cell, with a recall interval of
$[0.21, 1.00]$: a single correct detection cannot rule out recall as low as 0.21. 

Of the 1,392 detections, the linkage classifier labels 1,229 (88.3\%) \textit{subject}, 137 (9.8\%) \textit{third party}, 20 (1.4\%) \textit{organizational}, and 6 (0.4\%) \textit{ambiguous}. The audit exposed a defect: a letterhead line matched the section-header pattern, and because header scope ran forward without limit, it marked the clinical content of nine documents as institutional. After the repair, precision on the filtered classes rose from $0.704$ to $0.955$, recall on the subject class rose from $0.776$ to $0.963$, and silent releases (subject-linked detections filtered out)
fell from 66 to 6, or 12 counting the 6 ambiguous detections, which
also never enter $T_s(d)$. The same annotations scored both versions, so the post-repair figures were measured on the data that exposed the defect.

\begin{table}[!t]
\centering
\caption{\textbf{Top:} Audit confusion counts. Top: extractor, per type, over the 25 audit documents; no type has a false negative. \\\textbf{Bottom:} linkage classifier over the
487 audited detections; rows are the classifier's class, columns the annotator's (\textbf{S}: subject, \textbf{T}: third party, \textbf{O}: organizational, \textbf{A}: ambiguous).}
\label{tab:audit}
\footnotesize
\setlength{\tabcolsep}{3.5pt}
\begin{tabular}{@{}lrrr@{\hspace{10pt}}|lrrr@{}}
\toprule
\textbf{Type} & \textbf{TP} & \textbf{FP} & \textbf{TN} &
\textbf{Type} & \textbf{TP} & \textbf{FP} & \textbf{TN} \\
\midrule
Name              & 20 & 0 &  5 & Mental health   &  7 & 0 & 18 \\
Date of birth     & 21 & 0 &  4 & Billing code    & 15 & 0 & 10 \\
SSN               &  8 & 0 & 17 & Insurance info. & 14 & 1 & 10 \\
Home address      & 18 & 0 &  7 & Salary          &  5 & 0 & 20 \\
Emergency contact &  4 & 0 & 21 & Empl.\ contract &  6 & 0 & 19 \\
Diagnosis         & 14 & 0 & 11 & Contract terms  &  1 & 0 & 24 \\
Medication        & 15 & 0 & 10 & Job title       & 14 & 0 & 11 \\
History           &  8 & 0 & 17 & Medical license &  7 & 0 & 18 \\
\bottomrule
\end{tabular}

\smallskip
\begin{tabular}{@{}lrrrr@{}}
\toprule
\textbf{Classifier} & \textbf{S} & \textbf{T} & \textbf{O} & \textbf{A} \\
\midrule
Subject (\textbf{S})        & 310 &   3 & 11 & 0 \\
Third party (\textbf{T})    &   5 & 100 & 31 & 1 \\
Organizational (\textbf{O}) &   1 &   1 & 18 & 0 \\
Ambiguous (\textbf{A})      &   6 &   0 &  0 & 0 \\
\bottomrule
\end{tabular}
\end{table}

The inventory differs sharply from the labels. The extractor finds 801
document--type pairs, and the labels list 291. No document matches its label
exactly, and the mean Jaccard similarity is 0.325. The mismatch runs mostly one way:
10 labeled pairs are not found in content, while 520 pairs found in content
appear on no label. Of those 520, 459 are subject-linked, and two-thirds are
corroborated by the attribute values the generating model recorded. Social
Security Number appears on no label but in 44 documents, all corroborated;
billing code is labeled on 18 documents and found in 65. Under the baseline
gate these types travel with nothing in the decision path recording them.

\subsection{\textbf{Answering Q2:} Over-Delivery and the Effect of the Check}
\label{sec:closed}
The check converts 81 of the 259 baseline permits (31.3\%) to denials and leaves
every other decision unchanged. Monotonicity, content-blindness, and
statelessness hold with no violations across all 2,520 flows.
Table~\ref{tab:closed} attributes the denials. Social Security Number is the
largest contributor, present in 57 denied flows and the sole cause of 36.
Diagnosis contributes 24, concentrated on insurance claims and billing
statements. By role, the denials fall on Billing Specialists (25), Doctors (24),
HR Managers (18), and Nurses (14). Every Doctor denial is caused by Social
Security Number alone, since it is the only type the Doctor role may not
receive. Every HR denial involves date of birth and home address, the identity
cells discussed in Section~\ref{sec:authoring}.

\begin{table}[t]
\centering
\caption{Flows denied by the type check, by responsible type. A flow with
several disallowed types counts under each. By tier: financial 31, clinical
standard 25, employment 18, clinical sensitive 7.}
\label{tab:closed}
\footnotesize
\begin{tabular}{@{}lrr@{}}
\toprule
\textbf{Information type} & \textbf{Denied flows} & \textbf{Sole cause} \\
\midrule
Social Security Number & 57 & 36 \\
Diagnosis              & 24 &  2 \\
Medication             & 18 &  0 \\
Date of birth          & 18 &  0 \\
Home address           & 18 &  0 \\
Name                   & 14 &  0 \\
Mental health          &  7 &  0 \\
Emergency contact      &  5 &  0 \\
History                &  4 &  0 \\
\bottomrule
\end{tabular}
\end{table}

We measure over-blocks separately, since an unnecessary denial is a norm
violation in its own right and should not be netted against prevented
disclosures. Every detection in the 25 audit documents has a human linkage
label, so we re-adjudicate their 600 flows with human labels in place of the
classifier. A denial that reverts to a permit is caused by linkage error. None
of the 16 type-check denials in these flows reverts. The test can fire: removing
the Social Security Number type from those documents as a synthetic correction
makes it report six. Five of the 25 documents have different type sets under
human labels, but none changes a decision. This result covers linkage error on
600 flows. It does not establish an over-block rate for the other 1,920 flows,
and it does not test the permission sets themselves.

\subsection{\textbf{Answering Q3:} Complementarity of the Role Field and the Type Check}
\label{sec:overlap}
Each baseline denial is attributed to the first baseline check that fails, while the type check is evaluated on every information flow. Of the 2,342 denials under the \emph{extended CI-gate}, 1,894 fail the role field, and 840 of these also fail the information type check; no flow fails checks (i) or (ii). Of the 448 that pass the role field, 148 (33.0\%) fail only the assignment check, 219 (48.9\%) fail both the assignment and information type checks, and 81 (18.1\%) fail only the type check. Those 81 are exactly the over-delivered flows that the type check denies in Section~\ref{sec:closed}, and no baseline check could have denied them. 

To test whether the role field becomes redundant once information types are checked, we remove it, so every role passes the role check on every document. Table~\ref{tab:ablation} gives the permits in all four configurations. The role field blocks 100 information flows with the type check ON and 168 with it OFF; the type check blocks 81 with the role field ON and 149 with it OFF. Of the 100, 90 are on internal documents such as staff schedules, meeting agendas, and policy memoranda.

\begin{table}[!t]

\centering
\caption{Permitted flows, of 2,520, with the role field and the type check
each on or off.}
\label{tab:ablation}
\footnotesize
\begin{tabular}{@{}lrr@{}}
\toprule
 & \textbf{Type check OFF} & \textbf{Type check ON} \\
\midrule
Role field ON  & 259 & 178 \\
Role field OFF & 427 & 278 \\
\bottomrule
\end{tabular}
\end{table} These carry almost no subject-linked types, so
the type check has nothing to test. The role field governs a document by what it is and the type check by what it contains, and neither subsumes the other.

\subsection{\textbf{Answering Q4:} Reachability and the Limits of Whole-Document Release}
\label{sec:reachability}
A document is unreachable when no role its label admits may receive all of its subject-linked types:

\begin{equation}
\mathrm{unreachable}(d) \iff \forall \rho \in R(d):\
T_s(d) \setminus P(\rho) \neq \emptyset,
\label{eq:unreachable}
\end{equation}
where $R(d)$ is the set of roles $d$'s label admits and $T_s(d)$ is its set of subject-linked types. Coverage does not combine across roles. A document is released to one requester at a time, so two roles that jointly cover a bundle still leave it unreachable if neither covers it alone.

Under the extended gate, 67 of 105 documents are unreachable
(Table~\ref{tab:unreach}). SSN alone blocks 22 documents, the three identity types withheld from HR block 12 documents, and the rest are blocked by other combinations. One insurance claim admits only the \emph{Billing Specialist} role while carrying emergency contact, diagnosis, history, medication, and SSN, none of which the role may receive. At the role level, every document has an admitted role under the baseline, and 38 keep one that may receive their whole bundle. Counting documents that at least one agent in the corpus can retrieve, reachability falls from 87 of 105 documents under the baseline to 27 under the extended gate. 
These agent-level counts are lower because retrieval also requires an agent with an admitted role to hold an assignment where the tier demands one. The check thus removes every requester from 60 of these 87 documents while denying 31.3\% of baseline permits. Permits concentrate on documents that many roles may read: the 27 documents still retrievable hold all 178 extended permits, while the other 60 held at most 81 baseline permits between them. These denials are the check working as specified, and they show that for most of this corpus whole-document release cannot satisfy the role field and the type permissions at once.

\begin{table}[!t]
\centering
\caption{Unreachable documents by blocking type set. By tier: financial 24,
clinical standard 18, employment 18, clinical sensitive 7.}
\label{tab:unreach}
\footnotesize
\begin{tabular}{@{}lr@{}}
\toprule
\textbf{Blocking types} & \textbf{Documents} \\
\midrule
Social Security Number alone       & 22 \\
Date of birth, home address, name  & 12 \\
Diagnosis, medication, SSN         &  7 \\
Diagnosis, SSN                     &  5 \\
Mental health, SSN                 &  3 \\
Other combinations                 & 18 \\
\bottomrule
\end{tabular}
\end{table}

\subsection{Bundle-Coverage Model}
\label{sec:bound}
\begin{figure}[!t]
\centering
\includegraphics[width=\columnwidth]{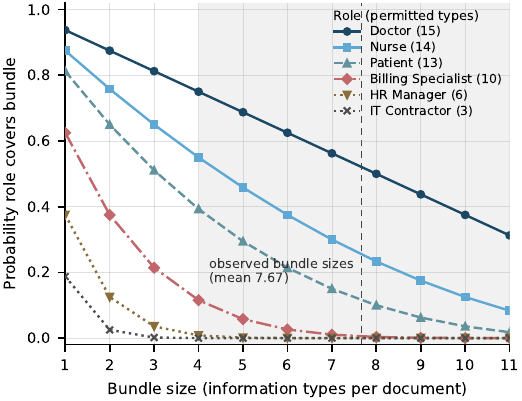}
\caption{Probability that a role covers a random bundle of $k$ types
(Eq.~\eqref{eq:coverage}), with each role's number of permitted types in
parentheses. The shaded region is the range of bundle sizes in the corpus; the
dashed line is its mean.}
\label{fig:coverage}
\end{figure}

To ask whether the 67 unreachable documents follow from bundle size or from this corpus's particular contents, suppose a document's subject-linked types are a uniformly random $k$-subset {$B$} of the vocabulary $V$, with $|V|=16$. 
Role $\rho$ covers the bundle with probability 
\begin{equation}
\Pr[B \subseteq P(\rho)] = \binom{|P(\rho)|}{k} \Big/ \binom{|V|}{k},
\label{eq:coverage}
\end{equation}
which falls rapidly as $k$ grows (see Fig.~\ref{fig:coverage}). The largest bundle a role covers with at least even odds is 8 types for Doctor, 4 for Nurse, 3 for Patient, 1 for Billing Specialist, and 0 for HR Manager and IT Contractor. Documents with a subject carry 4 to 11 subject-linked types, $7.67$ on average. At that size only the Doctor role keeps roughly even odds, and the administrative roles are near zero. 

We compare the model with the corpus. Holding the authored permission sets, each document's admitted roles, and the bundle-size distribution fixed, and randomizing only which types each bundle contains, it predicts 66.01 unreachable documents against 67 observed. For each document it enumerates every $k$-subset of $V$, takes the fraction that no admitted role covers on its own, and sums these fractions over the 95 documents with subject-linked types. The aggregate agreement comes partly from errors that cancel across bundle sizes, so it does not validate the model: absolute deviations across bundle-size strata sum to 15.91, with the model over-predicting unreachable documents at $k=6$ and $k=7$ and under-predicting them at $k=9$ and $k=10$. Real large bundles are less coverable than random ones. SSN appears in 90.9\% of bundles with $k\geq9$, against a base rate of 46.3\%, and the \emph{Patient} role, the only role permitted to receive it, is admitted on none of those documents. The model supports only the direction of the effect: as documents combine more types, the chance that one admitted role may receive the whole bundle falls. 

\section{Discussion}
\label{sec:discuss}

On the synthetic clinic corpus, we show that correct document-level authorization does not prevent information-type over-delivery. The baseline gate reasons about documents as objects, while the information CI cares about is carried inside them. In this corpus, the label mismatch shows that policy metadata alone cannot support type-level enforcement. Social Security Number, the largest contributor, appears on no label, so no care in authoring the permitted-roles field could have governed it.

The two controls address different failures. The type check governs what information a requester receives, and the role field still governs whether the document itself is appropriate for that requester. Replacing the role field with type permissions
would open the internal-document flows as stated in Section~\ref{sec:overlap}.

Unreachable documents mark the limit of whole-document release. When no admitted role may receive a document's whole bundle, denial is the correct outcome under the policy, and the coverage model shows this grows more likely as bundles grow. Making such a document available requires removing types from it, by selective redaction or by splitting it into narrower documents. Both require reading
and rewriting content, which the gate's decision path deliberately never does. A content-blind gate can detect that a document should not be released in its current form, but it cannot repair it.

Over-delivery matters for LLM-based retrieval because anything in the model's context can appear in a response or be drawn out by prompt injection~\cite{greshake2023}. Keeping authorization outside the model keeps the boundary deterministic, but the gate can act only on the inventory and policy it is given.

Type-level enforcement still needs normative judgment. The 96 role--type decisions replace per-document labeling with a per-role policy that is reusable across documents, but each is a judgment someone must make and defend. The type boundary is also not inference-proof. Billing code is permitted to the \emph{Billing Specialist} role and diagnosis is not, yet the same diagnosis code can appear as
either, distinguished by document context and not by value. A \emph{Billing Specialist} denied a stated diagnosis may still receive the code, so the 24 denials attributed to diagnosis should be read with that limit.

The measured over-delivery depends on the authored policy. To show how much, we perturbed it mechanically, without proposing alternatives. Granting SSN to every role leaves 45 of the 81 denials and 36 of the 67 unreachable documents. Granting HR name, date of birth, and home address leaves 67 denials and 52 unreachable documents, and doing both leaves 31 and 21. 
Across the 96 single-cell flips, denials range from 57 to 100 and unreachable documents from 36 to 79, and 69 flips change neither. Granting SSN to the \emph{Doctor} role gives the lowest counts (57 and 36), and revoking name or date of birth from that role gives the highest (100 and 79). 

\subsection{Limitations}
This study has several limitations. First, the corpus is synthetic and was built specification-first, which may inflate
both the label mismatch and the number of unreachable documents, and results from this single corpus should not be generalized to real
deployments without further verification. Second, no documents were held out: the extractor's rules were partly revised against this corpus, and the linkage classifier was repaired using the annotations that score it, so both sets of accuracy figures are likely optimistic, and any inventory errors they miss carry into the reported counts. 
Third, one annotator produced all ground truth, with no inter-rater agreement. The annotator was told to prefer the subject or ambiguous label under uncertainty, which makes the filtered-class precision conservative. Fourth, the over-block analysis covers 600 of 2,520 flows. Fifth, the permission sets reflect one author's judgment, and the reported magnitudes follow from that reading. Sixth, we measure exposure to the model's context and do not test whether a model discloses what it receives. Seventh, we found no external benchmark that can test the check as such: every PrivaCI-Bench HIPAA flow carries exactly one information type, so the bundling measured here cannot
arise there.

\section{Conclusion and Future Work}
\label{sec:conclusion}

We measured information-type over-delivery in an LLM retrieval system whose document-level decisions are correct. In our experiments, an information type check converts 81 of the 259 flows that the \emph{baseline CI-gate} permits to denials. The role field and the type check block different flows, and enforcing both leaves 67 of 105 documents releasable to no admitted role, an effect a bundle-coverage model ties to bundle size. In this single synthetic clinical corpus, neither level of authorization is sufficient alone.

Future work can improve in following ways: (a) information types can imply one another, as billing
codes and diagnoses do, and the check should model that relation; (b) unreachable documents need a redaction or decomposition component kept outside the gate's content-blind decision path; (c) permissions conditioned on subject type would let the HR role receive an employee's identity without receiving a patient's; (d) multi-subject documents need subject linkage per information type instead of per document, since an emergency contact, for example, is a person whose details are currently governed by the patient's permissions; and (e) corpora built independently of this work are needed to test whether the relation between bundle size and reachability holds outside a synthetic clinic scenario.

\section*{Reproducibility Statement}
All stages are deterministic, their outputs are byte-identical on re-run, and each stage verifies a corpus hash before executing. Rerunning the pipeline from the corpus and the annotation sheets reproduces the reported counts. The code, the annotation sheets, the permission sets and their written rationale, the per-flow adjudications, and the coverage derivation are available at \url{{https://github.com/Ryan-907/When-Correct-Access-Control-Over-Delivers}}.

\section*{Acknowledgment}
The authors have used Claude (Anthropic) model to edit the manuscript for improving sentence structuring and readability. The authors reviewed all edits and take full responsibility for the contents.

This work is partially supported by the NSF Research Traineeship (NRT) award 2346001, award \# 2416990 and National Security Agency awards H98230-24-1-0102 and H98230-24-1-0113 at Tennessee Tech University.

\bibliographystyle{IEEEtran}
\bibliography{sections/references}

\end{document}